\documentclass[a4paper,conference]{IEEEtran}
\IEEEoverridecommandlockouts
\usepackage{cite}
\usepackage{amsmath,amssymb,amsfonts}
\usepackage{algorithmic}
\usepackage{graphicx}
\usepackage{textcomp}
\usepackage{xcolor}
\usepackage{comment}
\usepackage{listings}
\usepackage{float}
\usepackage{url}
\usepackage{pgfplots}
\usepackage{colortbl}
\usepackage{multirow}
\usepackage{tikz}
\usetikzlibrary{matrix}
\usetikzlibrary{
    arrows.meta,
    positioning,
    calc,
    matrix,
    decorations.pathreplacing
}

\def\BibTeX{{\rm B\kern-.05em{\sc i\kern-.025em b}\kern-.08em
    T\kern-.1667em\lower.7ex\hbox{E}\kern-.125emX}}
\begin{document}

\title{Matrix Multiplier Unit Based on LUTRAM Memory-Distributed Systolic Arrays on FPGAs\\
}

\author{
  \IEEEauthorblockN{
    Jhon~Gaitán~Aguilar, 
    Paulo~C.~Cordero~Villalobos, 
    Fabián~A.~Picado~García,\\
    Luis~G.~Le\'on-Vega, 
    Jorge~Castro-God\'{i}nez\\
  }
  \vspace{3pt}
  \IEEEauthorblockA{
     Instituto Tecnol\'ogico de Costa Rica, Cartago, Costa Rica\\
  }
  
}

\maketitle

\begin{abstract}
Systolic arrays have gained renewed relevance driven by the computational demands of modern deep learning workloads, where matrix operations represent a dominant bottleneck. This work proposes the design and optimization of a matrix multiplication accelerator based on a systolic array, evaluated on an AMD Kria KV260 FPGA platform. This work uses High-Level Synthesis with Vitis HLS 2023.2 for rapid architectural exploration at the Register-Transfer Level. Starting from an open-source baseline design, four incremental optimizations are systematically evaluated: matrix tiling for scalability, array partitioning for memory hierarchy control, shift-register memory bindings to remove BRAM-induced pipeline stalls, and transfer-loop restructuring with direct accumulation to achieve single-cycle initiation intervals. The final design targets $32{\times}32$ matrix tiles and achieves a latency of 6.9--9.7~$\mu$s at 83\% DSP and 33\% LUT utilization. When normalized by output count, the optimized architecture delivers a $1.5{\times}$--$2.1{\times}$ improvement in throughput over the baseline, while sustaining the larger $32{\times}32$ problem size within on-chip resource limits.
\end{abstract}


\section{Introduction}

Artificial intelligence (AI) has become important across industrial and everyday applications. As AI workloads continue to diversify, their algorithms and models must adapt to different application requirements and hardware platforms. These models are computationally intensive and rely heavily on mathematical operations, whose implementation directly affects performance and numerical accuracy. Among these operations, matrix multiplication is the most important.

Efficient matrix multiplication is essential for AI acceleration. Although AI models are defined in software, their execution depends on hardware capable of implementing operations accurately and efficiently. Systolic arrays provide an effective approach for accelerating matrix multiplication by enabling parallel computation and data reuse without a proportional increase in memory traffic \cite{SAM}. Their flexibility also makes them suitable for a wide range of applications, including very-large-scale integration (VLSI) systems.

Field-programmable gate arrays (FPGAs) have emerged as an interesting platform for AI acceleration~\cite{9114815}. Their reconfigurability enables the implementation and evaluation of customised hardware architectures, making them particularly suitable for prototyping and architectural exploration. FPGAs can also serve as development platforms for designs intended for eventual implementation as application-specific integrated circuits (ASICs). Therefore, developing FPGA-based systolic arrays for matrix multiplication is a promising approach to improving computational performance while maintaining efficient memory usage.

\section{Background and related work}

Matrix multiplication supports applications ranging from statistics and economics to machine learning, support-vector machines, convolutional neural networks, and transformers~\cite{llm-study}. It decomposes into scalar multiplications and additions, which are commonly combined into multiply-accumulate (MAC) units~\cite{bip2023,tecs}.

SA4 demonstrates the efficiency of 4-bit quantization and DSP packing, achieving 13.8$\times$ higher GOPS/DSP and 49$\times$ higher GOPS/kLUT than a default systolic array \cite{sa4}. Other designs explore multiple precisions and dataflows: \cite{yolov3_tiny_sa_fpga} uses a homogeneous array for 8-, 16-, and 32-bit operation, whereas HeSA \cite{HeSA} supports heterogeneous output-stationary dataflows.

SiLago \cite{3484175} enables composable matrix-multiplication blocks with post-layout cost estimates, while \cite{3052256} provides a constraint-driven, parameterized HLS workflow. AFHRE \cite{14010168} accelerates exploration through closed-form resource estimates: its DSP estimates match Vivado HLS, other resource errors remain below approximately 11\%, and estimation is 40$\times$--610$\times$ faster than synthesis. These works emphasize composability, parameterization, and rapid design-space exploration.

\section{Study of Other Solutions} \label{study_solutions}

Existing approaches provide useful capabilities but leave a gap addressed by this work. HLS-based designs and SiLago improve portability and design-space exploration, while INT8 and heterogeneous arrays improve arithmetic density or dataflow flexibility \cite{3052256,3484175,9114815,HeSA}. AFHRE accelerates resource estimation rather than changing the architecture \cite{14010168}, and conventional systolic designs do not specifically address buffering and control overhead \cite{SAM,yolov3_tiny_sa_fpga}.

Within the observed challenges, there are particularly three:

\begin{enumerate}
    \item Reducing memory traffic and data-movement overhead.
    \item Reducing latency overhead caused by buffer-based data delivery.
    \item Balancing LUT and FF usage through hierarchical scaling.
\end{enumerate}

\section{Proposed Methods}

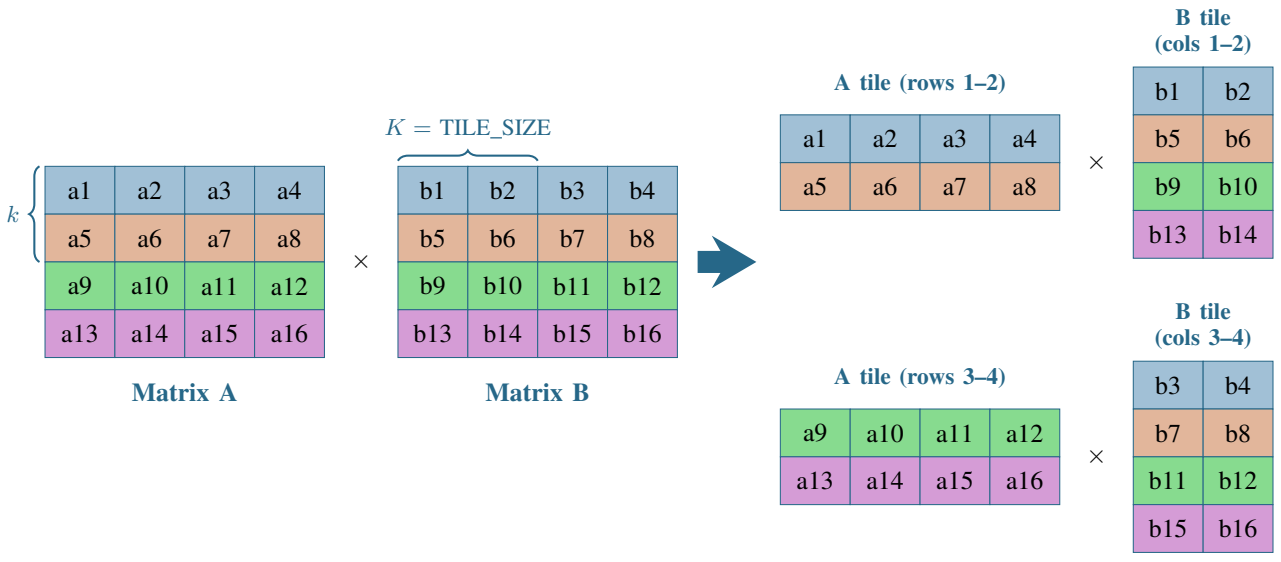
\begin{figure}
    \centering
    \resizebox{\columnwidth}{!}{%
        \definecolor{myblue}{RGB}{38,103,136}
\definecolor{gridblue}{RGB}{161,192,214}
\definecolor{gridorange}{RGB}{226,182,155}
\definecolor{gridgreen}{RGB}{135,219,143}
\definecolor{gridpurple}{RGB}{213,156,214}

\begin{tikzpicture}[>=Stealth]

    \foreach \r/\c/\val/\bg in {
        3/0/a1/gridblue,   3/1/a2/gridblue,   3/2/a3/gridblue,   3/3/a4/gridblue,
        2/0/a5/gridorange, 2/1/a6/gridorange, 2/2/a7/gridorange, 2/3/a8/gridorange,
        1/0/a9/gridgreen,  1/1/a10/gridgreen, 1/2/a11/gridgreen, 1/3/a12/gridgreen,
        0/0/a13/gridpurple,0/1/a14/gridpurple,0/2/a15/gridpurple,0/3/a16/gridpurple} {
        \node[rectangle, draw=myblue, fill=\bg, minimum width=0.95cm, minimum height=0.65cm] 
        at (\c * 0.95, \r * 0.65) {\val};
    }
    
    \node at (3.825, 0.975) {$\times$};
    
    \foreach \r/\c/\val/\bg in {
        3/0/b1/gridblue,   3/1/b2/gridblue,   3/2/b3/gridblue,   3/3/b4/gridblue,
        2/0/b5/gridorange, 2/1/b6/gridorange, 2/2/b7/gridorange, 2/3/b8/gridorange,
        1/0/b9/gridgreen,  1/1/b10/gridgreen, 1/2/b11/gridgreen, 1/3/b12/gridgreen,
        0/0/b13/gridpurple,0/1/b14/gridpurple,0/2/b15/gridpurple,0/3/b16/gridpurple} {
        \node[rectangle, draw=myblue, fill=\bg, minimum width=0.95cm, minimum height=0.65cm] 
        at (4.8 + \c * 0.95, \r * 0.65) {\val};
    }

    \node[text=myblue, font=\bfseries] at (1.425, -0.8) {Matrix A};
    \node[text=myblue, font=\bfseries] at (6.225, -0.8) {Matrix B};

    \draw[decorate, decoration={brace, amplitude=4pt}, myblue, thick] 
        (-0.55, 0.975) -- (-0.55, 2.275) node[midway, left=4pt, font=\small] {$k$};
        
    \draw[decorate, decoration={brace, amplitude=4pt}, myblue, thick] 
        (4.325, 2.35) -- (6.225, 2.35) node[midway, above=6pt, font=\small] {$K = $ TILE\_SIZE};

    \draw[-{Stealth[length=6mm, width=7mm]}, line width=3mm, myblue] (8.4, 0.975) -- (9.2, 0.975);

    \foreach \r/\c/\val/\bg in {
        1/0/a1/gridblue,   1/1/a2/gridblue,   1/2/a3/gridblue,   1/3/a4/gridblue,
        0/0/a5/gridorange, 0/1/a6/gridorange, 0/2/a7/gridorange, 0/3/a8/gridorange} {
        \node[rectangle, draw=myblue, fill=\bg, minimum width=0.95cm, minimum height=0.65cm] 
        at (10.0 + \c * 0.95, 2.0 + \r * 0.65) {\val};
    }
    
    \node at (13.825, 2.325) {$\times$};

    \foreach \r/\c/\val/\bg in {
        3/0/b1/gridblue,   3/1/b2/gridblue,
        2/0/b5/gridorange, 2/1/b6/gridorange,
        1/0/b9/gridgreen,  1/1/b10/gridgreen,
        0/0/b13/gridpurple,0/1/b14/gridpurple} {
        \node[rectangle, draw=myblue, fill=\bg, minimum width=0.95cm, minimum height=0.65cm] 
        at (14.8 + \c * 0.95, 1.35 + \r * 0.65) {\val};
    }

    \node[text=myblue, font=\bfseries\small] at (11.425, 3.4) {A tile (rows 1--2)};
    \node[text=myblue, font=\bfseries\small, align=center] at (15.275, 4.1) {B tile\\(cols 1--2)};

    \foreach \r/\c/\val/\bg in {
        1/0/a9/gridgreen,  1/1/a10/gridgreen,  1/2/a11/gridgreen,  1/3/a12/gridgreen,
        0/0/a13/gridpurple, 0/1/a14/gridpurple, 0/2/a15/gridpurple, 0/3/a16/gridpurple} {
        \node[rectangle, draw=myblue, fill=\bg, minimum width=0.95cm, minimum height=0.65cm] 
        at (10.0 + \c * 0.95, -2.0 + \r * 0.65) {\val};
    }
    
    \node at (13.825, -1.675) {$\times$};

    \foreach \r/\c/\val/\bg in {
        3/0/b3/gridblue,   3/1/b4/gridblue,
        2/0/b7/gridorange, 2/1/b8/gridorange,
        1/0/b11/gridgreen,  1/1/b12/gridgreen,
        0/0/b15/gridpurple,0/1/b16/gridpurple} {
        \node[rectangle, draw=myblue, fill=\bg, minimum width=0.95cm, minimum height=0.65cm] 
        at (14.8 + \c * 0.95, -2.65 + \r * 0.65) {\val};
    }

    \node[text=myblue, font=\bfseries\small] at (11.425, -0.6) {A tile (rows 3--4)};
    \node[text=myblue, font=\bfseries\small, align=center] at (15.275, 0.1) {B tile\\(cols 3--4)};

\end{tikzpicture}
    }
    \caption{Tiling example for $4\times4$ input matrices with \lstinline{TILE\_SIZE}=2 and \lstinline{TILE\_FACTOR}=2 (the latter is not shown).}
    \label{fig:tiling_impl}
    \vspace{-5mm}
\end{figure}

We address the challenges identified in Section~\ref{study_solutions} as follows:
\paragraph{Tiling to Reduce Memory Traffic}
Tiling reduces memory accesses by reusing loaded rows and columns of the input matrices while computing a corresponding region of the output matrix \cite{tiling_tut_web}. Operations within each tile can also be executed in parallel. Fig.~\ref{fig:tiling_impl} illustrates the tiling strategy used in this work.

\paragraph{Mitigating Data Supply Overheads via Shift-Register Memory Bindings}
A critical bottleneck in the baseline systolic array is the latency introduced by buffer-based data delivery. HLS tools commonly infer Block RAM (BRAM) hierarchies for local arrays that feed the processing elements (PEs). Although BRAM provides dense storage, its multi-cycle reads and routing requirements can disrupt the continuous dataflow of a highly parallel array, causing PE stalls and additional area overhead.

To reduce this penalty, we replaced the BRAM buffer hierarchy with localized distributed structures. Using explicit memory-binding pragmas (\texttt{\#pragma HLS BIND\_STORAGE}), the input data channels were mapped to shift-register logic (SRL) and distributed LUTRAM. This propagation scheme provides zero- or single-cycle access aligned with the systolic computation and avoids BRAM read latency.

\begin{figure}[t]
    \centering
    \resizebox{\columnwidth}{!}{%
    \begin{tikzpicture}[
    >=Stealth,
    node distance=0.5cm and 0.4cm,
    inputbox/.style={rectangle, draw, fill=orange!20, align=center, minimum width=1.4cm, minimum height=1.2cm},
    brambox/.style={rectangle, draw, fill=orange!50, align=center, minimum width=6cm, minimum height=1.8cm, font=\bfseries},
    pewait/.style={rectangle, draw, fill=gray!30, align=center, minimum width=2.8cm, minimum height=1.3cm},
    shiftbox/.style={rectangle, draw, fill=green!40, align=center, minimum width=2.8cm, minimum height=1.2cm},
    peactive/.style={rectangle, draw, fill=cyan!20, align=center, minimum width=2.8cm, minimum height=1.3cm},
    title1/.style={font=\bfseries\color{red!70!black}, align=center},
    title2/.style={font=\bfseries\color{green!60!black}, align=center},
    stalltext/.style={align=center, font=\small, text=black}, 
    zerotext/.style={align=center, font=\small, text=green!50!black}
]
\coordinate (mid_pe) at (0,0);
\node[pewait] (pew2) at (-1.6, 0) {Processing\\Element (Wait/\\Idle)};
\node[pewait] (pew3) at ( 1.6, 0) {Processing\\Element (Wait/\\Idle)};
\node[pewait, left=of pew2] (pew1) {Processing\\Element (Wait/\\Idle)};
\node[pewait, right=of pew3] (pew4) {Processing\\Element (Wait/\\Idle)};
\node[brambox, above=2.8cm of mid_pe] (bram) {Giant BRAM Buffer Block\\(Multi-cycle Latencies /\\Bottleneck)};
\node[inputbox, left=0.8cm of bram] (in1) {Input\\A[X]};
\draw[->] (in1) -- (bram);
\node[title1, above=0.5cm of bram] (t1) {BASELINE DESIGN: CENTRALIZED BRAM\\MEMORY};
\coordinate (split) at ([yshift=-0.8cm]bram.south);
\draw[orange, thick] (bram.south) -- node[pos=0.5, right, stalltext, xshift=2pt] {Stall\\Cycles} (split);
\draw[orange, thick] (pew1.north |- split) -- (pew4.north |- split);
\draw[->, orange, thick] (pew1.north |- split) -- (pew1.north);
\draw[->, orange, thick] (pew2.north |- split) -- (pew2.north);
\draw[->, orange, thick] (pew3.north |- split) -- (pew3.north);
\draw[->, orange, thick] (pew4.north |- split) -- (pew4.north);
\path (pew2.south) -- (pew3.south) coordinate[midway] (bottom_pe);
\node[title2, below=0.6cm of bottom_pe] (t2) {OPTIMIZED DESIGN: DISTRIBUTED SHIFT\\REGISTERS};
\coordinate (y_sr) at ([yshift=-0.8cm]t2.south);
\node[shiftbox] (sr1) at (pew1.south |- y_sr) {Shift Reg.\\(LUTRAM)};
\node[shiftbox] (sr2) at (pew2.south |- y_sr) {Shift Reg.\\(LUTRAM)};
\node[shiftbox] (sr3) at (pew3.south |- y_sr) {Shift Reg.\\(LUTRAM)};
\node[shiftbox] (sr4) at (pew4.south |- y_sr) {Shift Reg.\\(LUTRAM)};
\node[inputbox, left=0.8cm of sr1] (in2) {Input\\A[X]};
\draw[->] (in2) -- (sr1);
\draw[->] (sr1) -- (sr2);
\draw[->] (sr2) -- (sr3);
\draw[->] (sr3) -- (sr4);
\node[peactive, below=1.2cm of sr1] (pea1) {Processing\\Element\\(Active)};
\node[peactive, below=1.2cm of sr2] (pea2) {Processing\\Element\\(Active)};
\node[peactive, below=1.2cm of sr3] (pea3) {Processing\\Element\\(Active)};
\node[peactive, below=1.2cm of sr4] (pea4) {Processing\\Element\\(Active)};
\draw[->, green!60!black, thick] (sr1) -- node[pos=0.5, right, zerotext, xshift=2pt] {Zero-Lat\\Access} (pea1);
\draw[->, green!60!black, thick] (sr2) -- node[pos=0.5, right, zerotext, xshift=2pt] {Zero-Lat\\Access} (pea2);
\draw[->, green!60!black, thick] (sr3) -- node[pos=0.5, right, zerotext, xshift=2pt] {Zero-Lat\\Access} (pea3);
\draw[->, green!60!black, thick] (sr4) -- node[pos=0.5, right, zerotext, xshift=2pt] {Zero-Lat\\Access} (pea4);
\end{tikzpicture}
    }
    \caption{Structural transition from a baseline centralized BRAM buffer (which induces repetitive stall cycles) to an optimized distributed Shift-Register memory supply, enabling continuous zero-latency PE execution.}
    \label{fig:memory_bottleneck}
\end{figure}
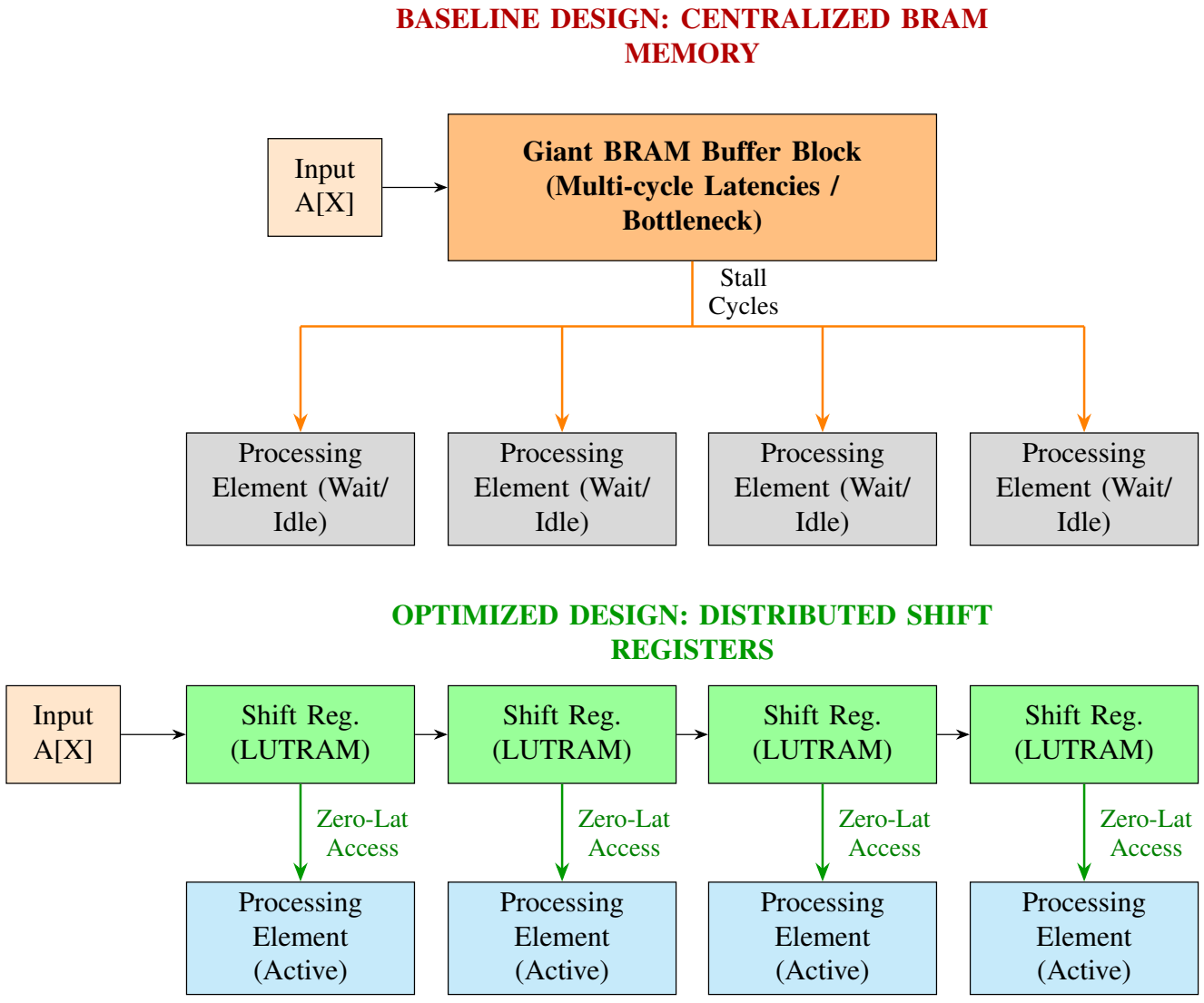

Fig.~\ref{fig:memory_bottleneck} illustrates the transformation. The centralized BRAM buffer in the baseline intermittently stalls the PEs, whereas the optimized design distributes the data across localized shift registers mapped to LUTRAM, keeping the array active.

\paragraph{Balancing LUT and FF Usage Through Hierarchical Scaling}

FPGA resources are finite, and HLS may distribute them unevenly across the hierarchical RTL design. HLS pragmas can guide this allocation; for example, \texttt{ALLOCATION} limits hardware instances, \texttt{ARRAY\_PARTITION} divides arrays into smaller memories or elements, and \texttt{PIPELINE} enables concurrent loop or function execution. These directives require a balance because reducing LUT or FF usage can affect latency or other resources.

\begin{figure}
    \centering

    \begin{tikzpicture}[
    scale=0.4,
    transform shape,
    >=Stealth,
    font=\Large,
    line/.style={-Stealth, thick},
    bram/.style={
        draw,
        fill=cyan!35,
        minimum width=5cm,
        minimum height=10cm
    },
    chunk/.style={
        draw,
        fill=red!35,
        minimum width=2.9cm,
        minimum height=0.9cm
    },
    pe/.style={
        draw,
        rounded corners=8pt,
        fill=orange!40,
        minimum width=4cm,
        minimum height=8cm
    }
]

\node[bram] (bram) {};

\node at (bram.center) {\textbf{BRAM}};

\node[chunk] (c1) at ($(bram.north)+(0,-1.2)$) {Chunk 1};
\node[chunk] (c2) at ($(bram.north)+(0,-3.0)$) {Chunk 2};
\node[chunk] (c3) at ($(bram.south)+(0,3.0)$) {Chunk 3};
\node[chunk] (c4) at ($(bram.south)+(0,1.2)$) {Chunk 4};

\node[pe,right=7cm of bram] (pe) {};
\node at (pe.center) {\textbf{PEs}};

\coordinate (p1) at ($(pe.west)+(0,3.1)$);
\coordinate (p2) at ($(pe.west)+(0,1.5)$);
\coordinate (p3) at ($(pe.west)+(0,-1.5)$);
\coordinate (p4) at ($(pe.west)+(0,-3.1)$);

\draw[line]
(c1.east) -- ++(2,0) -- ++(0,-0.7) -- (p1);

\draw[line]
(c2.east) -- ++(2,0) -- ++(0,-0.5) -- (p2);

\draw[line]
(c3.east) -- ++(2,0) -- ++(0,0.5) -- (p3);

\draw[line]
(c4.east) -- ++(2,0) -- ++(0,0.7) -- (p4);

\end{tikzpicture}
    \caption{Memory partitioning diagram}
    \label{mempar}
    \vspace{-5mm}
\end{figure}
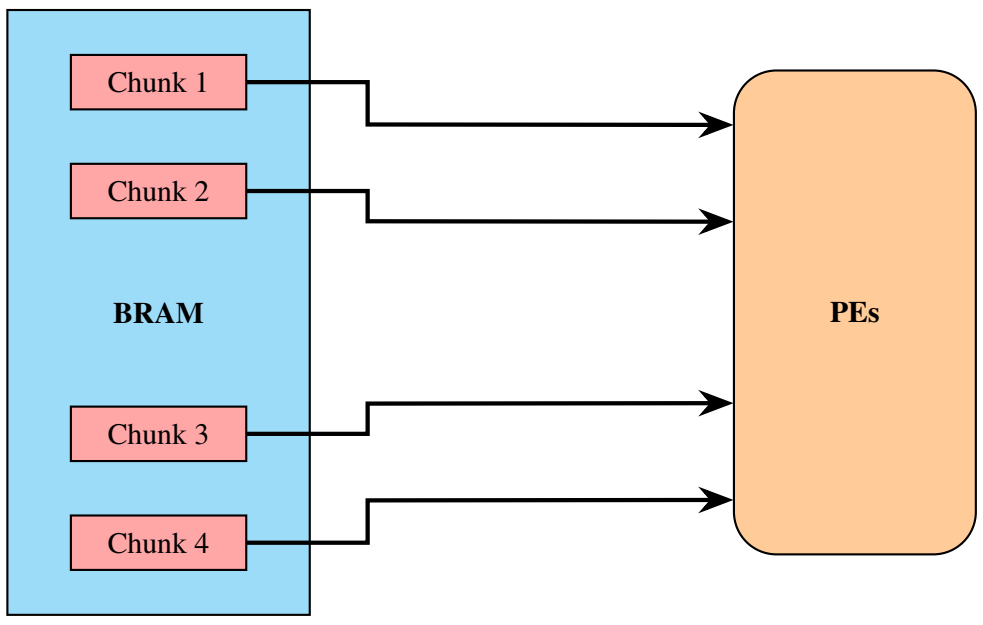

Memory partitioning is useful when HLS would otherwise implement the entire array in registers. As illustrated in Fig.~\ref{mempar}, the arrays are divided into chunks so that inactive data can be stored in BRAM.

\begin{figure} 
    \centering
    \resizebox{\columnwidth}{!}{%

\definecolor{myblue}{RGB}{38,103,136}
\definecolor{gridblue}{RGB}{147,185,206}
\definecolor{gridorange}{RGB}{232,171,141}
\definecolor{gridgreen}{RGB}{124,198,131}

\newcommand{\drawlineararray}[2]{
    \begin{scope}[shift={(#1,#2)}]
        \foreach \i in {0,1,2} \draw[fill=gridblue, draw=myblue] (\i*0.6, -0.3) rectangle ++(0.6, 0.6);
        \foreach \i in {3,4,5} \draw[fill=gridorange, draw=myblue] (\i*0.6, -0.3) rectangle ++(0.6, 0.6);
        \foreach \i in {6,7,8} \draw[fill=gridgreen, draw=myblue] (\i*0.6, -0.3) rectangle ++(0.6, 0.6);
    \end{scope}
}

\newcommand{\drawmatrix}[2]{
    \begin{scope}[shift={(#1,#2)}]
        \foreach \x in {0,1,2} {
            \draw[fill=gridblue, draw=myblue]   (\x*0.6,  0.3) rectangle ++(0.6, 0.6);
            \draw[fill=gridorange, draw=myblue] (\x*0.6, -0.3) rectangle ++(0.6, 0.6);
            \draw[fill=gridgreen, draw=myblue]  (\x*0.6, -0.9) rectangle ++(0.6, 0.6);
        }
    \end{scope}
}

\begin{tikzpicture}[
    >=Stealth,
    block/.style={rectangle, draw=myblue!50!black, line width=0.5pt, rounded corners=3mm, fill=myblue, text=white, align=center, font=\small},
    axi/.style={block, minimum width=2.2cm, minimum height=8.5cm, font=\large},
    opbox/.style={block, minimum width=3.8cm, minimum height=1.4cm},
    sysbox/.style={block, minimum width=4.5cm, minimum height=3.2cm},
    conn/.style={->, line width=1pt, myblue},
    revconn/.style={<-, line width=1pt, myblue}
]

    \node[axi] (axi) at (0, 0) {AXI};

    \node[opbox] (br1) at (4, 3) {Bus read};
    \node[opbox] (br2) at (4, 0) {Bus read};
    \node[opbox] (bw)  at (4, -3) {Bus write};

    \node[opbox] (memA) at (8.5, 3) {Local memory\\Matrix A};
    \node[opbox] (memB) at (8.5, 0) {Local memory\\Matrix B};
    \node[opbox] (memC) at (8.5, -3) {Local memory\\Matrix C};

    \node[sysbox] (sys3) at (13.9, -0.4) {};
    \node[sysbox] (sys2) at (13.7, -0.2) {};
    \node[sysbox] (sys1) at (13.5, 0) {Systolic-array\\Matrix multiply\\Tiled-fashion};

    \draw[conn] (axi.east |- br1.west) -- (br1.west);
    \draw[conn] (axi.east |- br2.west) -- (br2.west);
    \draw[revconn] (axi.east |- bw.west) -- (bw.west); 

    \draw[conn] (br1.east) -- (memA.west);
    \draw[conn] (br2.east) -- (memB.west);
    \draw[revconn] (bw.east) -- (memC.west); 

    \draw[conn] (memA.east) -| (sys1.north);
    \draw[conn] (memB.east) -- (sys1.west |- memB.east);
    \draw[conn] (sys1.south) |- (memC.east);

    \node[align=center, text=myblue, font=\small] at (13.5, -3.7) {TILE.FACTOR times\\the execution of this\\block in parallel};

    \drawlineararray{5.5}{6.0}
    \drawmatrix{12.5}{6.0}
    \draw[-{Stealth[length=3mm, width=4mm]}, line width=1.5mm, myblue] (11.3, 6.0) -- (12.1, 6.0);

    \drawlineararray{5.5}{-6.0}
    \drawmatrix{12.5}{-6.0}
    \draw[-{Stealth[length=3mm, width=4mm]}, line width=1.5mm, myblue] (12.1, -6.0) -- (11.3, -6.0);

\end{tikzpicture}
    }
    \caption{Target matrix-multiplier architecture using a systolic array for each output tile and HLS pragmas to guide synthesis.}
    \label{fig:target_arch}
    \vspace{-5mm}
\end{figure}
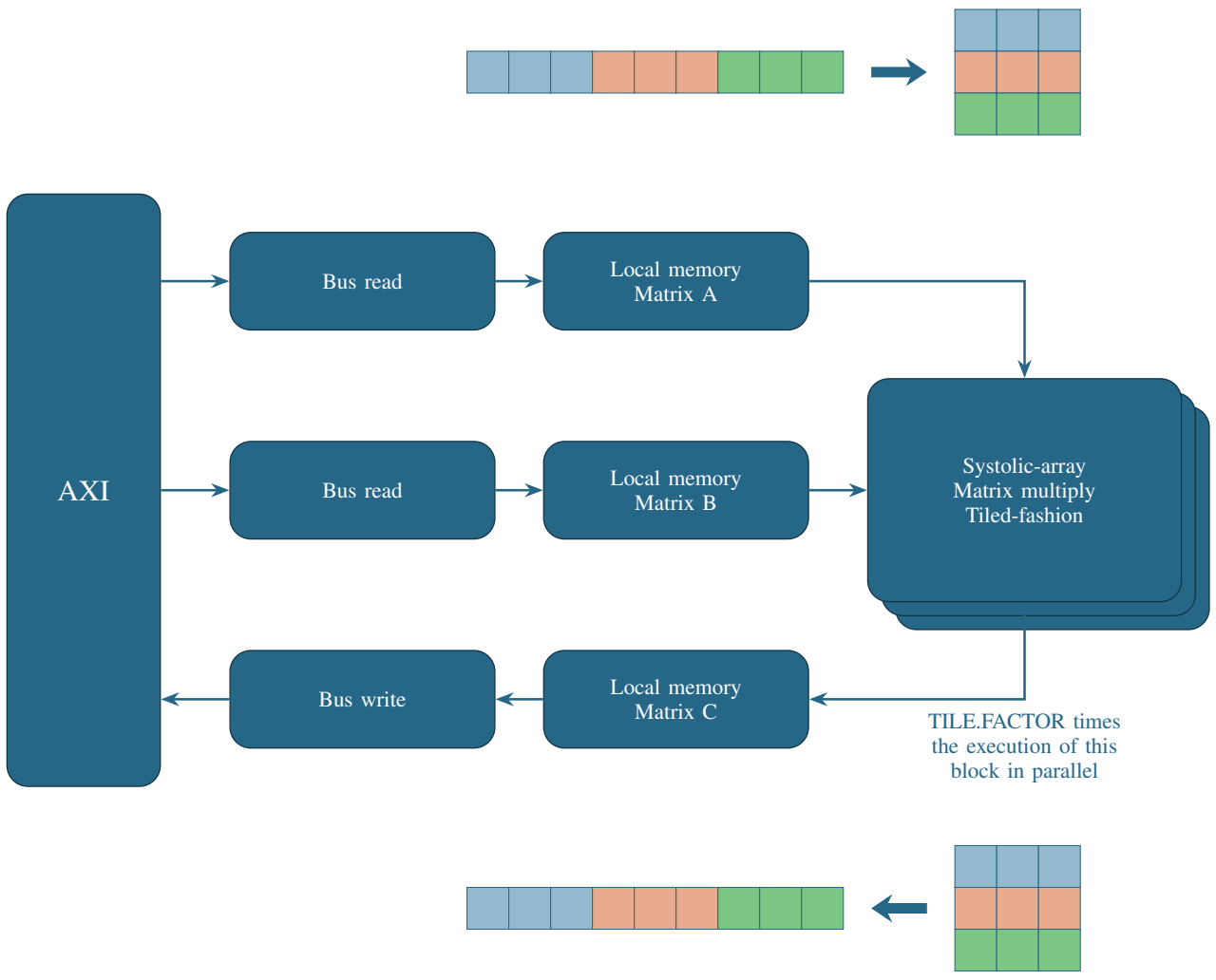

Fig.~\ref{fig:target_arch} shows the resulting target architecture. The AXI interface and burst read/write blocks are required to connect the FPGA's processing system to the programmable logic.

\section{Results and analysis}

\begin{table*}[htbp]
\caption{Comparison of Resource Utilization and Latency across different architectural optimizations}
\begin{center}
\begin{tabular}{|c|c|c|c|c|c|c|c|}
\hline
\textbf{Architecture}&\textbf{Matrix size}&\multicolumn{4}{|c|}{\textbf{Resource Utilization}} & \multicolumn{2}{|c|}{\textbf{Latency}} \\
\cline{3-8}
\textbf{Design} & & \textbf{\textit{DSP [\%]}} & \textbf{\textit{FF [\%]}} & \textbf{\textit{LUT [\%]}} & \textbf{\textit{BRAM [\%]}} & \textbf{\textit{Cycles}} & \textbf{\textit{Absolute [$\mu s$]}} \\
\hline
Baseline \cite{mmult_sys_array_base_code} & $8{\times}8$ & 15 & 7 & 9 & 0 & 279 & 0.921 \\
\hline
Optimized w/ Tiling \cite{tiling_tut_web} &\multirow{4}{*}{$32{\times}32$} & 82 & 23 & 70 & 0 & 5384 & 17.767 \\
\cline{1-1}\cline{3-8}
Memory Partitioning &  & 82 & 17 & 45 & 36 & 5405 & 17.836 \\
\cline{1-1}\cline{3-8}
Shift-Register Memory Bindings & & 82 & 18 & 37 & 2 & 6041 & 19.350 \\
\cline{1-1}\cline{3-8}
Pipeline \& Buffer Optimizations & & 83 & 17 & 33 & 2 & 2091--2943 & 6.900--9.712 \\
\hline
All Optimizations$^{\dagger}$ &$8{\times}8$ & 6 & 4 & 8 & 2 & 170--226 & 0.561--0.746 \\
\hline
\end{tabular}
\vspace{0.4em}\\
{\footnotesize $^{\dagger}$All proposed optimizations applied to an $8{\times}8$ matrix for direct comparison with the baseline; confirms efficiency gains independently of problem scale. Using a 16-bit data width and synthesized for the AMD KV260 at 300 MHz}
\label{tab:overall_results}
\end{center}
\end{table*}

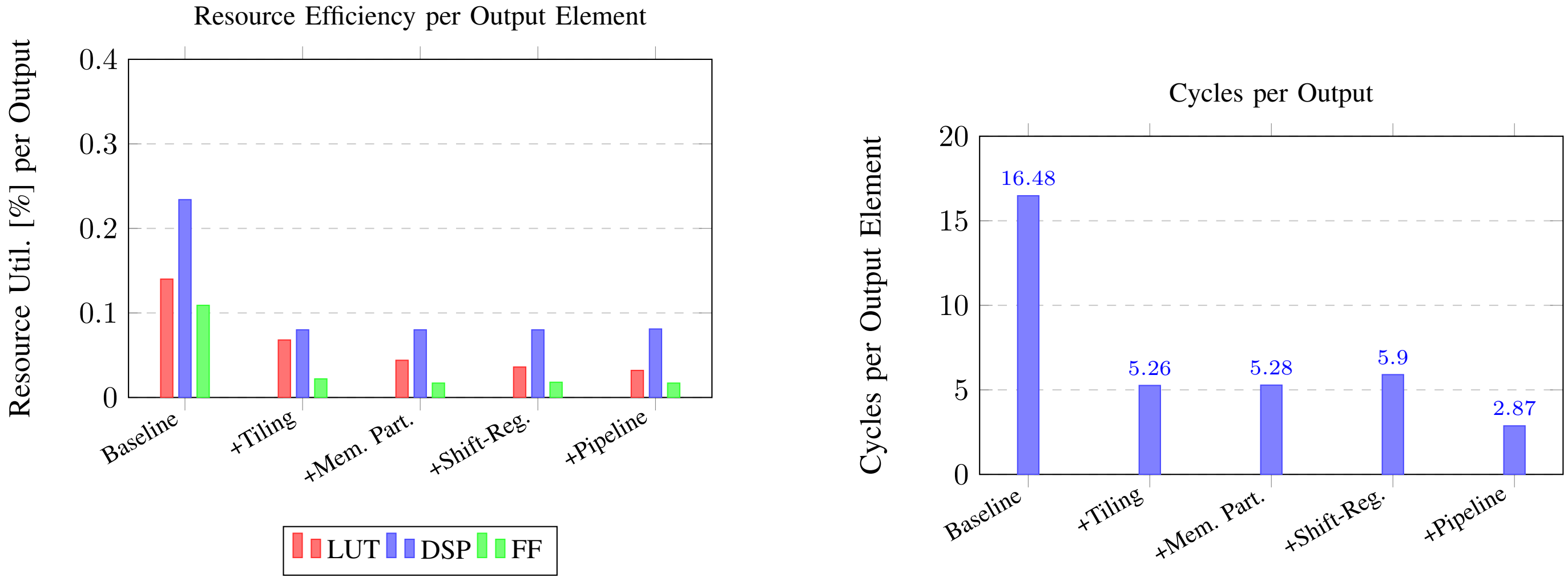
\begin{figure*}[htbp]
\centering
\begin{tikzpicture}
\begin{axis}[
    ybar,
    bar width=4pt,
    width=0.46\linewidth,
    height=5.5cm,
    ylabel={Resource Util.\ [\%] per Output},
    symbolic x coords={Baseline, Tiling, MemPart, ShiftReg, Pipeline},
    xtick=data,
    xticklabels={Baseline, {+Tiling}, {+Mem.\ Part.}, {+Shift-Reg.}, {+Pipeline}},
    x tick label style={rotate=30, anchor=east, font=\footnotesize},
    ymin=0, ymax=0.4,
    enlarge x limits=0.12,
    ymajorgrids=true,
    grid style={dashed, gray!40},
    legend style={at={(0.5,-0.38)}, anchor=north, legend columns=3, font=\small},
    legend cell align=left,
    title={Resource Efficiency per Output Element},
    title style={font=\small},
]
\addplot+[fill=red!55, draw=red!80] coordinates {
    (Baseline, 0.14) (Tiling, 0.068) (MemPart, 0.044) (ShiftReg, 0.036) (Pipeline, 0.032)};
\addplot+[fill=blue!50, draw=blue!70] coordinates {
    (Baseline, 0.234) (Tiling, 0.080) (MemPart, 0.080) (ShiftReg, 0.080) (Pipeline, 0.081)};
\addplot+[fill=green!55, draw=green!80] coordinates {
    (Baseline, 0.109) (Tiling, 0.022) (MemPart, 0.017) (ShiftReg, 0.018) (Pipeline, 0.017)};
\legend{LUT, DSP, FF}
\end{axis}
\end{tikzpicture}
\hfill
\begin{tikzpicture}
\begin{axis}[
    ybar,
    bar width=7pt,
    width=0.46\linewidth,
    height=5.5cm,
    ylabel={Cycles per Output Element},
    symbolic x coords={Baseline, Tiling, MemPart, ShiftReg, Pipeline},
    xtick=data,
    xticklabels={Baseline, {+Tiling}, {+Mem.\ Part.}, {+Shift-Reg.}, {+Pipeline}},
    x tick label style={rotate=30, anchor=east, font=\footnotesize},
    ymin=0, ymax=20,
    ymajorgrids=true,
    grid style={dashed, gray!40},
    nodes near coords,
    nodes near coords style={font=\scriptsize, anchor=south},
    every node near coord/.append style={/pgf/number format/.cd, fixed, precision=2},
    title={Cycles per Output},
    title style={font=\small},
]
\addplot+[fill=blue!50, draw=blue!70] coordinates {
    (Baseline, 16.48)
    (Tiling, 5.26)
    (MemPart, 5.28)
    (ShiftReg, 5.90)
    (Pipeline, 2.87)
};
\end{axis}
\end{tikzpicture}
\caption{(a) Resource utilization per output element across all optimization stages, demonstrating progressive efficiency gains. Lower values indicate better hardware utilization per computed output. (b) Cycles per output element (bars, left axis) and achieved throughput in Moutputs/s at 300~MHz (line, right axis) across all optimization stages; worst-case latency used for Pipeline \& Buffer. All designs target 16-bit data on the AMD KV260 at 300~MHz.}
\label{fig:efficiency}
\vspace{-5mm}
\end{figure*}

The baseline design from \cite{mmult_sys_array_base_code} implements a basic systolic matrix multiplier and serves as the reference for all subsequent optimizations. Each technique is integrated incrementally, and its effect on resource utilization and latency is evaluated with Vitis HLS 2023.2 for the AMD Kria KV260 (xck26-sfvc784-2LV-c) at 300~MHz. The implementations are available in the project repository \cite{our_repo}.

\paragraph{Tiling to Reduce Memory Traffic}

To implement tiling, the systolic-array computation was refactored into a function parameterized by \lstinline{TILE_SIZE}. This value is the ratio of \lstinline{MAX_SIZE} to \lstinline{TILE_FACTOR}, which define the maximum square-matrix dimension and the number of equally sized output tiles, respectively. The function preserves row-major access while restricting the rows and columns processed per invocation. To guide the HLS tool toward systolic dataflow, \texttt{\#pragma HLS UNROLL} was parameterised by the number of processing elements (PEs) in each dimension, causing each scalar operation in the C model to become an independent hardware unit. Inter-PE registers enable pipelined data flow, and the tile-iteration loop is also unrolled by \lstinline{TILE_FACTOR}.

The data representation was refined for resource efficiency. The baseline uses native \lstinline{int}, which adds overhead for fixed-precision workloads. The refactored design uses the arbitrary-precision \lstinline{ap_int} type, parameterized by \lstinline{DATA_BIT_SIZE}. The accumulator and output matrix use twice the operand width to prevent overflow during accumulation.

As reported in Table~\ref{tab:overall_results}, tiling increases DSP utilization by 67 percentage points, from 15\% to 82\%, because loop unrolling replicates multiplier and adder units across the two-dimensional PE grid. Latency increases to 5,384 clock cycles because of the tiled execution schedule. The peak frequency at this stage is 421.41~MHz, indicating that timing closure was maintained. The following subsections address the remaining resource overheads.

\paragraph{Memory Partitioning for LUT and FF Balance}

To mitigate the resource imbalance introduced by tiling, \texttt{\#pragma HLS ARRAY\_PARTITION} was applied to partition the input and output arrays into fixed-size memory segments. Rather than instantiating entire arrays in distributed registers, this approach offloads inactive segments to Block RAM (BRAM), limiting the number of simultaneously active elements and thereby reducing LUT and FF pressure. The partitioning granularity is governed by the partition factor: a smaller value confines active data to fewer elements, reducing fabric resource consumption at the cost of increased latency, whereas a larger value exposes greater parallelism at the expense of higher LUT and FF utilization. A partition factor of 8 was selected for the results reported in Table~\ref{tab:overall_results}.

As shown in Table~\ref{tab:overall_results}, memory partitioning reduced LUT utilization from 70\% to 45\% and FF utilization from 23\% to 17\%, while DSP utilization remained unchanged at 82\%. The expected trade-offs manifest as a marginal increase in latency (from 5,384 to 5,405 cycles) and a significant rise in BRAM consumption (from 0\% to 36\%), as array segments are offloaded to on-chip block memories.

\paragraph{Shift-Register Memory Bindings}

To evaluate the impact of replacing BRAM-inferred buffers with distributed shift-register structures, the explicit \texttt{\#pragma HLS BIND\_STORAGE} directive was applied to map the local input matrix buffers onto Shift-Register Logic (SRL) and Distributed LUTRAMs. This substitution eliminates the multi-cycle read latencies inherent to BRAM hierarchies and aligns data delivery with the single-cycle rhythm of the systolic compute pipeline.

As reported in Table~\ref{tab:overall_results}, this transformation reduced BRAM utilization from 36\% to 2\%, confirming that the buffer footprint was successfully redistributed to distributed fabric resources. LUT utilization declined further from 45\% to 37\%, while DSP utilization remained constant at 82\%. The trade-off introduced by this memory redistribution is a moderate increase in execution latency from 5,405 to 6,041 clock cycles (19.350~$\mu s$), attributable to the additional routing complexity of distributed shift-register chains relative to the localized access pattern of BRAM. Nevertheless, the resulting architecture presents a favorable resource profile for deployment in BRAM-constrained edge environments.

\paragraph{Pipeline and Buffer Optimizations}

The final stage addressed two bottlenecks in the data transfer and accumulation paths. In the transfer stages, a data-dependent branch prevented the HLS scheduler from achieving an Initiation Interval of 1; restructuring these into branch-free nested loops with an explicit \texttt{HLS PIPELINE II=1} directive recovered approximately 3,072 cycles for a $32{\times}32$ matrix. In the accumulation path, an intermediate staging buffer required initialization and drain phases that contributed pure latency overhead; eliminating this buffer and writing partial results directly to the output array removed approximately 2,048 additional cycles.

As shown in Table~\ref{tab:overall_results}, the combined optimizations reduced the cycle count from 6,041 to 2,091--2,943 cycles (6.900--9.712~$\mu s$), a 51\%--65\% reduction, while DSP and BRAM utilization remained at 83\% and 2\%, respectively. The 83\% DSP occupancy reflects the instantiation of $32{\times}32 = 1{,}024$ independent multiply-accumulate units required to sustain \texttt{II=1} across the full PE grid. Because the final design targets $32{\times}32$ matrices ($16{\times}$ more outputs than the $8{\times}8$ baseline), a normalized comparison is more meaningful despite different matrix sizes: as illustrated in Fig.~\ref{fig:efficiency}, the final design achieves 2.04--2.87 cycles/output versus 4.36 for the baseline ($1.5{\times}$--$2.1{\times}$ improvement). For a direct same-size reference, the fully optimized $8{\times}8$ variant also reduces latency to 170--226 cycles while lowering DSP/FF/LUT utilization to 6/4/8\%.

Relative to SA4 \cite{sa4}, which reports $13.8{\times}$ GOPS/DSP and $49{\times}$ GOPS/kLUT through 4-bit DSP packing, our design achieves a $1.5{\times}$--$2.1{\times}$ normalized throughput improvement over the baseline at 16-bit precision, showing that pipeline stabilization and stall elimination can still deliver measurable efficiency gains without relying on low-bit quantization. Finally, while AFHRE \cite{14010168} provides rapid resource estimation ($40{\times}$ to $610{\times}$ faster than Vivado HLS with BRAM/LUT/FF errors under 11\%), the results shown here complement it by demonstrating architectural gains in BRAM usage, LUT balance, and cycles/output that analytical estimators do not directly produce.


\section{Conclusion}

This work demonstrated the incremental optimization of a systolic array matrix multiplication accelerator on the AMD Kria KV260 FPGA using High-Level Synthesis. Each proposed optimization was applied in succession and evaluated against a common set of resource utilization and latency metrics. Matrix tiling, enabled by the \texttt{HLS UNROLL} directive, allowed the baseline systolic dataflow to be preserved at scale through parameterized tile size and count, at the cost of increased DSP utilization (67 percentage points) and LUT pressure (61 percentage points) due to the expanded parallel multiply-accumulate grid and its inter-PE propagation registers. The \texttt{ARRAY\_PARTITION} and \texttt{BIND\_STORAGE} directives subsequently restored resource balance by offloading inactive array segments to BRAM and redistributing input buffers to shift-register fabric, respectively, reducing LUT and FF consumption while maintaining pipeline throughput. The final pipeline restructuring eliminated stall-inducing control-flow patterns and a redundant accumulation buffer, achieving a 51\%--65\% reduction in clock cycles relative to the shift-register binding stage and yielding a $1.5{\times}$--$2.1{\times}$ improvement in normalized throughput efficiency over the baseline.

Future work will focus on evaluating the accelerator under realistic inference workloads, with particular attention to convolutional neural network (CNN) inference pipelines. Given the demonstrated control over BRAM consumption achieved through shift-register memory bindings, the architecture presents a promising candidate for edge deployment scenarios where resource and power budgets are tightly constrained. An analysis of power efficiency alongside latency and resource utilization would further characterize the suitability of this design for near-sensor compute applications.

\section*{Acknowledgements}

This work was supported by the Costa Rica Institute of Technology under the research project 1360058 (Generación Automática de Hardware para Aplicaciones de Aprendizaje Automático basadas en FPGA). The results of this work were partially supported by AMD through the Heterogeneous Accelerated Compute Clusters (HACC) program.

\bibliographystyle{IEEEtran} 
\bibliography{refs} 

\end{document}